\documentclass[11pt]{article}
\usepackage[margin=1in]{geometry}
\usepackage{array}
\usepackage[T1]{fontenc}
\usepackage{lmodern}
\usepackage{microtype}
\usepackage{amsmath,amssymb,booktabs,graphicx,xcolor}
\usepackage[numbers,sort&compress]{natbib}
\usepackage[colorlinks=true,linkcolor=blue!50!black,citecolor=blue!50!black,urlcolor=blue!50!black]{hyperref}
\hypersetup{pdftitle={BloqSeed: a matched-control hardware test of a quantum seeding stage for LABS up to N = 67},
  pdfauthor={Karthikeya Machiraju, Sreekuttan L S}}
\usepackage[font=small,skip=4pt]{caption}
\newcommand{\srand}{\sigma_{\mathrm{rand}}}
\newcommand{\bq}{BloqSeed}
\newcommand{\zc}{z_{\mathrm{comb}}}

\title{\bq{}: a matched-control hardware test of a quantum\\
seeding stage for low-autocorrelation binary sequences up to $N=67$}
\author{Karthikeya Machiraju\thanks{Corresponding author: \href{mailto:karthikeya@bloq.in}{karthikeya@bloq.in}}
\qquad Sreekuttan L S\thanks{\href{mailto:sreekuttan@bloq.in}{sreekuttan@bloq.in}}\\[4pt]
Bloq Quantum}
\date{11 December 2026}

\begin{document}
\maketitle

\begin{abstract}
\bq{} is a hybrid method for the low-autocorrelation binary sequence (LABS) problem in which a
shallow, problem-encoded quantum circuit supplies candidate sequences to a classical memetic tabu
search. We test its quantum stage on two IBM Heron processors for odd lengths $N=21$--$67$, using
10--33 qubits (one per free spin of a skew-symmetric encoding), and pair every encoded circuit with a
gate-for-gate control whose coefficients carry random signs. The encoded circuit gives a lower mean
energy than its control at all 13 lengths on both processors, with per-device $z$ of 2.5--23 at
$N=21$--$49$ and 3.3--6.7 at $N=53$--$67$, and in all 98 interleaved repeats. A loss model fitted on
the smaller sizes, about $0.47\%$ of the signal per two-qubit gate, set the circuit size at
$N=53$--$67$, and the measured gains there matched values written down before the runs to within
$0.005$ standard deviations. The effect is small: at $N=67$ the
mean energy is $0.7$--$1.0\%$ below random sampling, the best sampled energy (505--553) is far from
the best known (241), and the experiment shows neither a speedup nor competitive solution quality.
In noiseless simulation a deeper version of the quantum stage samples the optimum at a cost growing
as about $1.40^N$ ($N=12$--$28$), against $2.1^N$ for random sampling. With an earlier setting,
seeding lowered the median search cost to $0.21\times$ at $N=16$--$24$; this gain comes from
sampling the optimum directly, and where that fails, seeded and unseeded searches are
indistinguishable.
\end{abstract}

\section{Introduction}
The LABS problem asks for a sequence $s\in\{-1,+1\}^N$ minimizing
\begin{equation}
E(s)=\sum_{k=1}^{N-1}C_k(s)^2,\qquad C_k(s)=\sum_{i=1}^{N-k}s_i s_{i+k},
\label{eq:labs}
\end{equation}
or, equivalently, maximizing the merit factor $F=N^2/(2E)$. It is the ground-state problem of the
Bernasconi four-spin model~\cite{bernasconi1987}, has applications in radar and communications, and
is one of the problem classes of the QOBLIB benchmark library~\cite{koch2025qoblib}. Optima are
certified by exhaustive branch and bound up to $N=66$, with run time growing roughly as
$1.73^N$~\cite{mertens1996,packebusch2016}. The leading heuristic is memetic tabu search
(MTS)~\cite{gallardo2009}, whose time to reach the optimum grows roughly as
$1.34^N$~\cite{boskovic2017}; GPU implementations now reach best-known values well beyond
$N=66$~\cite{gpu_mts2025}.

Quantum approaches include the quantum approximate optimization algorithm
(QAOA)~\cite{farhi2014}, for which noiseless simulation gives a time-to-solution scaling of
$1.46^N$, or $1.21^N$ combined with quantum minimum finding~\cite{shaydulin2024}, and digitized
counterdiabatic quantum optimization (DCQO)~\cite{hegade2022,cadavid2024bfdcqo}. The approach
closest to ours is quantum-enhanced MTS (QE-MTS)~\cite{cadavid2025}, in which DCQO samples seed
MTS; it reports a scaling of about $1.24^N$ over $N=27$--$37$. On hardware, LABS has been run
with QAOA on trapped ions up to $N=18$~\cite{shaydulin2024}, with bias-field DCQO at $N=20$ on an
IBM processor~\cite{koch2025qoblib}, and with a qubit-efficient Pauli correlation encoding that
places $N=120$ on 10 trapped-ion qubits~\cite{pce2025}. Table~\ref{tab:prior} summarizes these runs.

Hardware demonstrations face a basic question that is separate from any scaling claim:
\emph{does the measured output depend on the problem that was encoded, or would a circuit of the
same shape with no problem information give the same result?} Comparing against uniform random
sampling does not answer it, because coherent errors, readout bias and compilation artefacts can
all shift an energy distribution. We therefore test every encoded circuit against a control that is
identical gate for gate and differs only in the signs of its coefficients.

This paper makes four contributions.
\begin{enumerate}
\item A matched-control hardware signal for the quantum stage of \bq{} at $N=21$--$67$
(10--33 qubits), replicated on two processors (Section~\ref{sec:results}). To our knowledge
these are the longest LABS instances run on quantum hardware with one qubit per free spin of the
encoding, and the first such runs beyond the range of certified optima.
\item A measured loss model, fitted on $N\le 45$, that sets how much of the cost function a device
can usefully carry and that forecast, before the runs, the effect at $N=53$--$67$
(Section~\ref{sec:loss}).
\item A plain account of what the hardware samples achieve against the best known sequences
(Section~\ref{sec:best}).
\item Noiseless simulations of the full method, placed in one controlled comparison with
counterdiabatic and random seeds (Section~\ref{sec:sim}).
\end{enumerate}

\section{Method}\label{sec:method}
\subsection{\bq{} in outline}
\bq{} has two stages.
\begin{enumerate}
\item \emph{Quantum stage.} A shallow circuit that encodes the LABS cost function is prepared and
measured repeatedly. Each measured bitstring is a candidate sequence.
\item \emph{Classical stage.} The $K_{\mathrm{pop}}$ lowest-energy \emph{distinct} candidates form
the initial population of an MTS~\cite{gallardo2009,cadavid2025}, which runs until it reaches a
target energy.
\end{enumerate}
The population is seeded with distinct candidates, not with copies of the single best one as in
QE-MTS~\cite{cadavid2025}; Section~\ref{sec:sim} shows why. The hardware experiments
(Section~\ref{sec:results}) test the quantum stage only.

\subsection{Skew-symmetric encoding}
For odd $N=2r+1$ with centre index $c=r+1$, a sequence is skew-symmetric if
$s_{c+d}=(-1)^d s_{c-d}$ for $d=1,\dots,r$. All odd-lag autocorrelations of such a sequence
vanish, and many of the best known sequences at odd $N$ are skew-symmetric. Fixing $s_c=+1$ leaves
$r=(N-1)/2$ free spins, which we map to $r$ qubits, so $N=67$ needs 33 qubits. Substituting into
Eq.~\eqref{eq:labs} gives a diagonal Hamiltonian
\begin{equation}
H=\sum_{m} c_m \prod_{i\in m} Z_i + \mathrm{const},
\label{eq:skewH}
\end{equation}
with integer coefficients and terms of weight one to four. The number of terms grows as
$\mathcal{O}(N^3)$: 106 at $N=21$, 1{,}905 at $N=53$ and 3{,}913 at $N=67$. The encoding halves
the qubit count, but the circuit can then output only skew-symmetric sequences, and even $N$ is not
covered.

\subsection{Quantum stage on hardware}
The hardware circuit is a single first-order Trotter step of a continuous-time quantum walk on
the hypercube of free spins: starting from $\lvert +\rangle^{\otimes r}$, it applies one layer of
problem-dependent phase rotations $\exp(-i\theta H_K)$, then one transverse-field mixer layer
$\exp(i\beta\sum_i X_i)$, and is measured in the computational basis. $H_K$ keeps only the $K$
terms of Eq.~\eqref{eq:skewH} with the largest $|c_m|$, with ties broken by a fixed ordering. At
$N=53$--$67$, $K=40$; the kept terms are two- and four-body (9--12 and 28--31 of them,
respectively).

The circuit has two continuous parameters, the phase scale $\theta$ and the mixer angle $\beta$.
They were fixed once, before any hardware run, from noiseless simulations at $N=13$--$33$, chosen
so that the circuit lowers the \emph{mean} energy, and they follow the same rule at every $N$; there
is no variational optimization on the device. All hardware runs use $\theta=0.1/N$ and $\beta=0.2$:
the integer-coefficient $H_K$ is scaled by $1/N$ and evolved for time $0.1$, so $\theta\approx0.0048$
at $N=21$ and $0.0015$ at $N=67$.

Why prune by coefficient magnitude, and why the control below works, follows from a first-order
expansion. To first order in $\theta$, the shift in mean energy is a sum over the kept terms of
$c_m c'_m$ times a factor that depends only on the term weight, where $c_m$ are the true
coefficients and $c'_m$ those used in the circuit. Terms with large $|c_m|$ therefore contribute the
most per gate, and replacing each $c'_m$ by $\pm c_m$ with a random sign gives zero shift in
expectation.

The commuting $Z$-rotations are synthesized jointly with the rustiq plugin~\cite{rustiq} of
Qiskit~\cite{qiskit2024}. Each circuit is transpiled at optimization level~3 with three transpiler
seeds, and the one with the fewest two-qubit gates is kept.

\subsection{Matched control}
For every encoded circuit we build control circuits from the same $K$ terms, with each coefficient
multiplied by an independent random sign. A control has the same Pauli strings and the same rotation
magnitudes, and after compilation the same two-qubit gate count as the encoded circuit at every
size. It carries no problem information on average. Each repeat uses a different sign pattern, so
the control arm is an ensemble average. Encoded and control circuits for all sizes are interleaved
within one job, so drift affects both arms equally.

\subsection{Execution and statistics}
Jobs ran through the Qiskit Runtime sampler (Qiskit 2.5, \texttt{qiskit-ibm-runtime} 0.48) with
dynamical decoupling~\cite{viola1999} and Pauli twirling of two-qubit gates~\cite{wallman2016}
enabled. No readout mitigation, post-selection or classical post-processing was applied: every
measured bitstring is converted to a sequence and scored with Eq.~\eqref{eq:labs}.

Let $\mu_{\mathrm{rand}}$ and $\srand$ be the mean and standard deviation of the energy of uniformly
random skew-symmetric sequences, estimated classically from $2\times10^5$ samples. We report the
\emph{gain} of an arm with mean energy $\bar E$ as $g=(\mu_{\mathrm{rand}}-\bar E)/\srand$. The test
statistic is the Welch $z$-score of the control mean minus the encoded mean; the hypothesis that the
encoded circuit carries problem information predicts $z>0$. When combining the two processors we
use Stouffer's method, $\zc=(z_1+z_2)/\sqrt{2}$.

Two designs were each run once on \texttt{ibm\_kingston} and once on \texttt{ibm\_fez}, all on
8 October 2026 (UTC; Table~\ref{tab:designs}). The design-A jobs also contained $N=53$--$65$ with
the design-A term counts ($K=76$--$98$, 383--562 two-qubit gates); there the signal was not
consistent ($\zc$ between $-0.6$ and $3.5$; Appendix~\ref{app:designA}), and design~B, with
$K=40$, was specified afterwards from the loss model of Section~\ref{sec:loss}.

\begin{table}[!htb]
\centering
\caption{Experimental designs. The four jobs together used 740\,s of QPU time.}
\label{tab:designs}
\small
\begin{tabular}{lcccccc}
\toprule
Design & $N$ & Terms $K$ & 2q gates & Repeats & Shots per arm & QPU s (kingston, fez) \\
\midrule
A & 21--49 & $\max(8,\lfloor 1.9N-25\rceil)$ & 65--351 & 3 & 18{,}000 & 128, 126 \\
B & 53--67 & 40 & 185--199 & 5 & 40{,}000--140{,}000 & 245, 241 \\
\bottomrule
\end{tabular}
\end{table}

\section{Hardware results}\label{sec:results}
\subsection{Design A}
\begin{figure}[!htb]
\centering
\includegraphics[width=\textwidth]{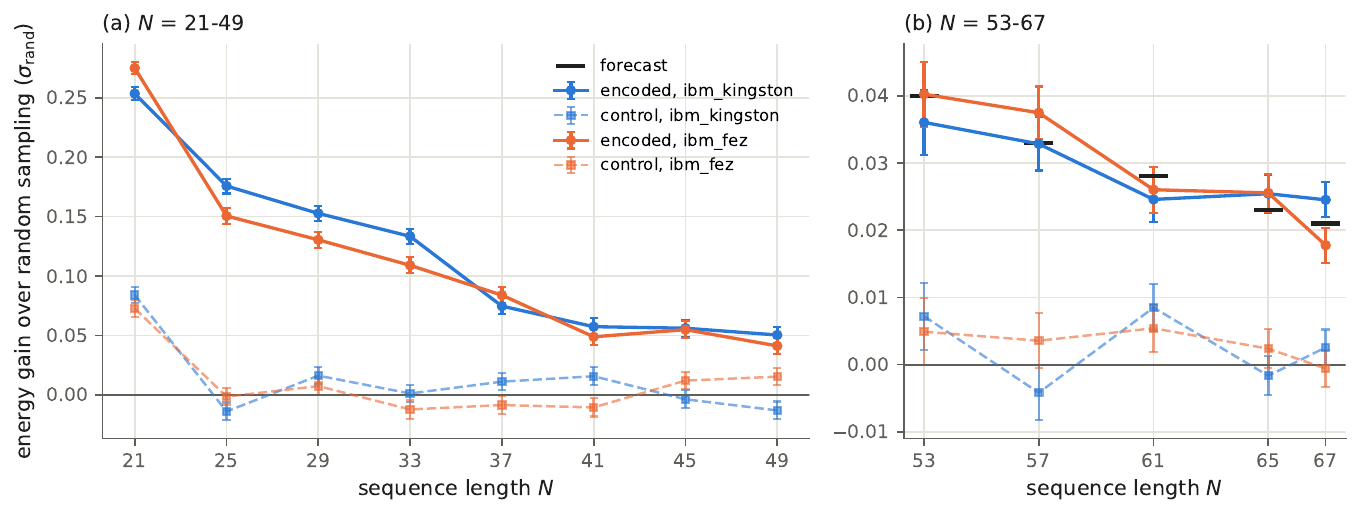}
\caption{Energy gain over uniform random sampling, in units of $\srand$, for the encoded circuit
(solid) and its sign-scrambled control (dashed) on two processors. Error bars are one standard
error. (a) Design A, $N=21$--$49$. (b) Design B, 40 kept terms, $N=53$--$67$; black bars mark the
forecast written down before the runs.}
\label{fig:gain}
\end{figure}

Figure~\ref{fig:gain}(a) shows design~A; per-device values are in Table~\ref{tab:a}
(Appendix~\ref{app:designA}). For $N=21$--$49$ the encoded circuit has a lower mean energy than its
control at every length on both processors, with $z$ between $2.5$ and $23$ per device and
$\zc\ge 6.1$ at every length, and the encoded gain falls from about $0.26\,\srand$ at $N=21$ to
$0.04$--$0.05\,\srand$ at $N=49$ as the circuits grow from 65 to 351 two-qubit gates. The control
gain of $+0.07$ to $+0.08\,\srand$ at $N=21$ comes from the three sign patterns drawn at that size,
not from the hardware: with only 15 kept terms their noiseless gains are $0.00$, $0.05$ and
$0.25\,\srand$, against $0.005\,\srand$ averaged over 200 patterns.

\subsection{A measured loss model and a forecast}\label{sec:loss}
\begin{figure}[!htb]
\centering
\includegraphics[width=0.46\textwidth]{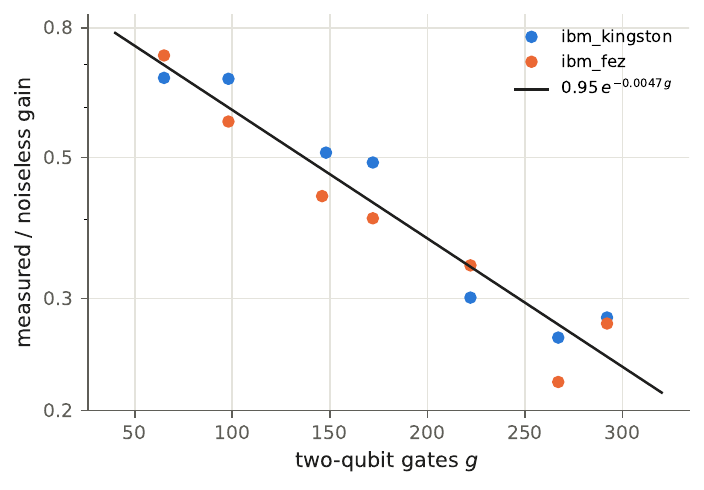}
\caption{Ratio of measured to exact noiseless gain for the encoded circuit of design~A at
$N=21$--$45$, against the number of two-qubit gates, with the fit of Eq.~\eqref{eq:loss}.}
\label{fig:cal}
\end{figure}

For $N\le 45$ the noiseless gain of the pruned circuit can be computed exactly.
Figure~\ref{fig:cal} shows the ratio of measured to noiseless encoded gain against the two-qubit
gate count $n_{2q}$ for the 14 design-A points with $N=21$--$45$. A single exponential describes
both processors:
\begin{equation}
\frac{g_{\mathrm{measured}}}{g_{\mathrm{noiseless}}}\approx 0.95\,e^{-0.0047\,n_{2q}},
\label{eq:loss}
\end{equation}
an effective signal loss of $0.47\%$ per two-qubit gate.

Equation~\eqref{eq:loss} turns the choice of $K$ into an optimization. Keeping more terms raises the
noiseless gain but costs gates, so the expected measured gain peaks at an intermediate $K$.
Design~A had been sized from the backend's reported two-qubit error, before the loss in
Fig.~\ref{fig:cal} was measured. Under the measured loss, the optimum at $N=49$--$53$ is close to
$K=40$, about half the design-A rule. At $N=53$, with $K=40$ and 185 gates, the noiseless gain is
$0.101\,\srand$ and Eq.~\eqref{eq:loss} forecasts a measured gain of $0.040\,\srand$.

Design~B fixes $K=40$ for $N=53$--$67$ and gives more shots to larger $N$. Its expected gains were
recorded before submission: $0.040\,\srand$ at $N=53$ from the model, and $0.033$, $0.028$, $0.023$
and $0.021\,\srand$ at $N=57$, $61$, $65$ and $67$ by extrapolating the trend, since those sizes are
beyond exact simulation.

\subsection{Design B}
Tables~\ref{tab:b} and~\ref{tab:forecast} and Fig.~\ref{fig:gain}(b) show the outcome. The encoded
circuit is below its control at all five lengths on both processors, with $z$ between $3.3$ and
$6.7$ per device and $\zc$ between $5.3$ and $8.8$. The largest instance, $N=67$, uses 33 qubits and
199 two-qubit gates and gives $z=5.9$ and $4.9$. The measured gains differ from the forecast by at
most $0.005\,\srand$. The two devices agree within their standard errors except at $N=67$, where they
differ by $0.007\,\srand$ (about two standard errors).

\begin{table}[!htb]
\centering
\caption{Design B ($K=40$). Mean energies of random skew-symmetric sequences
($\mu_{\mathrm{rand}}$), the encoded arm and the control arm.}
\label{tab:b}
\small
\begin{tabular}{rrrrr|rrr|rrr|r}
\toprule
 & & & & & \multicolumn{3}{c|}{\texttt{ibm\_kingston}} & \multicolumn{3}{c|}{\texttt{ibm\_fez}} & \\
$N$ & Qubits & Gates & Shots/arm & $\mu_{\mathrm{rand}}$ & $\bar E_{\mathrm{enc}}$ & $\bar E_{\mathrm{ctrl}}$ & $z$
 & $\bar E_{\mathrm{enc}}$ & $\bar E_{\mathrm{ctrl}}$ & $z$ & $\zc$ \\
\midrule
53 & 26 & 185 & 40{,}000  & 1325.8 & 1305.0 & 1321.7 & 4.2 & 1302.6 & 1323.0 & 5.1 & 6.6 \\
57 & 28 & 185 & 60{,}000  & 1537.9 & 1516.7 & 1540.6 & 6.5 & 1513.7 & 1535.6 & 6.0 & 8.8 \\
61 & 30 & 185 & 80{,}000  & 1768.2 & 1750.3 & 1762.0 & 3.3 & 1749.3 & 1764.2 & 4.2 & 5.3 \\
65 & 32 & 185 & 120{,}000 & 2014.7 & 1994.3 & 2016.0 & 6.7 & 1994.2 & 2012.8 & 5.8 & 8.8 \\
67 & 33 & 199 & 140{,}000 & 2144.0 & 2123.5 & 2141.8 & 5.9 & 2129.1 & 2144.5 & 4.9 & 7.6 \\
\bottomrule
\end{tabular}
\end{table}

\begin{table}[!htb]
\centering
\caption{Design B gains in units of $\srand$ (standard error $0.003$--$0.005$) against the forecast
recorded before submission.}
\label{tab:forecast}
\small
\begin{tabular}{rccccc}
\toprule
 & & \multicolumn{2}{c}{Encoded} & \multicolumn{2}{c}{Control} \\
$N$ & Forecast & \texttt{ibm\_kingston} & \texttt{ibm\_fez} & \texttt{ibm\_kingston} & \texttt{ibm\_fez} \\
\midrule
53 & 0.040 & $+0.036$ & $+0.040$ & $+0.007$ & $+0.005$ \\
57 & 0.033 & $+0.033$ & $+0.037$ & $-0.004$ & $+0.004$ \\
61 & 0.028 & $+0.025$ & $+0.026$ & $+0.008$ & $+0.005$ \\
65 & 0.023 & $+0.025$ & $+0.026$ & $-0.002$ & $+0.002$ \\
67 & 0.021 & $+0.025$ & $+0.018$ & $+0.003$ & $-0.001$ \\
\bottomrule
\end{tabular}
\end{table}

\subsection{Robustness checks}
Two further checks use the same shots and do not rely on the Gaussian approximation behind $z$.

\paragraph{Every repeat agrees.} Each size was run as 3 (design~A) or 5 (design~B) interleaved
repeats, each with a fresh control sign pattern. Splitting the shots by repeat, the encoded circuit
has the lower mean energy in all 98 repeats ($8\times3+5\times5$ per processor). If encoded and
control were exchangeable, each repeat would favour either arm with probability $1/2$, and a
one-sided sign test gives $p=2^{-98}\approx 3\times10^{-30}$. Counting also the 24 repeats of the
design-A jobs at $N=53$--$65$, 113 of 122 repeats favour the encoded arm.

\paragraph{The low-energy tail moves too.} Let $E_{10}$ be the 10th percentile of the energy of
random skew-symmetric sequences. The share of shots at or below $E_{10}$ is higher for the encoded
circuit than for its control at every size, on both processors. The enrichment is
largest at small $N$ (a factor of 1.31 and 1.45 at $N=21$) and shrinks with the signal: 1.03--1.08
at $N=45$--$49$ and 1.01--1.06 in design~B, with 1.04 and 1.01 at $N=67$. The last of these, a
share difference of 0.001 on \texttt{ibm\_fez}, is within its standard error.

\subsection{What the hardware samples achieve}\label{sec:best}
Table~\ref{tab:best} compares the lowest energy among all shots of each arm with the best known
energy at each length. Throughout design~B the best encoded sample has a merit factor of
4.1--5.1, against 8.2--9.3 for the best known sequences, and it is not better than the best control
sample: the encoded arm has the lower minimum in 3 of the 10 device--length pairs, the control arm
in 6, with one tie. Uniform random samples of the same size reach similar minima (last column). The
circuit shifts the bulk of the distribution, not its extreme tail, and at these sizes the best sample
is set by the number of shots rather than by the circuit.

\begin{table}[!htb]
\centering
\caption{Lowest energy among all shots of each arm (design~B), with the merit factor $F=N^2/(2E)$
in parentheses, against the best known energy $E^{\mathrm{best}}$~\cite{packebusch2016}, which is
the certified optimum for $N\le 65$ and the optimum among skew-symmetric sequences at $N=67$.
``Random'' is the median, over 20 draws, of the lowest energy among uniform random skew-symmetric
sequences, with as many samples as one arm has shots.}
\label{tab:best}
\small
\begin{tabular}{rr|rr|rr|r}
\toprule
 & & \multicolumn{2}{c|}{\texttt{ibm\_kingston}} & \multicolumn{2}{c|}{\texttt{ibm\_fez}} & \\
$N$ & $E^{\mathrm{best}}$ ($F$) & encoded & control & encoded & control & random \\
\midrule
53 & 170 (8.26) & 274 (5.13) & 290 (4.84) & 274 (5.13) & 338 (4.16) & 286 \\
57 & 188 (8.64) & 380 (4.28) & 356 (4.56) & 348 (4.67) & 308 (5.27) & 360 \\
61 & 226 (8.23) & 422 (4.41) & 358 (5.20) & 382 (4.87) & 454 (4.10) & 414 \\
65 & 240 (8.80) & 496 (4.26) & 496 (4.26) & 488 (4.33) & 472 (4.48) & 480 \\
67 & 241 (9.31) & 553 (4.06) & 465 (4.83) & 505 (4.44) & 489 (4.59) & 529 \\
\bottomrule
\end{tabular}
\end{table}

\subsection{Comparison with earlier hardware runs}
Table~\ref{tab:prior} lists the LABS experiments on quantum hardware that we are aware of. They are
not like for like: the direct-encoding runs used the full cost function on $N$ qubits and aimed at
the optimum, the Pauli-correlation run compresses 120 spins into 10 qubits, and this work runs a
pruned cost function and measures a shift of the mean against a matched control.

\begin{table}[!htb]
\centering
\caption{LABS on quantum hardware, as far as we are aware. QE-MTS~\cite{cadavid2025} reports
simulation only and is not listed.}
\label{tab:prior}
\small
\setlength{\tabcolsep}{4pt}
\begin{tabular}{lll>{\raggedright\arraybackslash}p{3.0cm}rr}
\toprule
Work & Algorithm & Encoding & Hardware & $N_{\max}$ & Qubits \\
\midrule
Shaydulin et al.~\cite{shaydulin2024} & QAOA ($p=1$) & one qubit per spin & Quantinuum H1-1 & 18 & 18 \\
Koch et al.~\cite{koch2025qoblib} & BF-DCQO & one qubit per spin & \texttt{ibm\_marrakesh} & 20 & 20 \\
Sciorilli et al.~\cite{pce2025} & PCE solver & Pauli corr.\ (quadratic) & IonQ Forte-1 & 120 & 10 \\
This work & one-step walk & skew, one qubit per free spin & \texttt{ibm\_kingston}, \texttt{ibm\_fez} & 67 & 33 \\
\bottomrule
\end{tabular}
\end{table}

\section{Simulation of the full method}\label{sec:sim}
The hardware circuit is a reduced, single-step version of the quantum stage. In noiseless
statevector simulation we can run a deeper version, with the full cost function and several Trotter
steps on one qubit per sequence element (all $N$, odd and even), and connect it to the classical
stage. These results use two parameter settings, which we keep apart. The parameter rule of this
deeper circuit, in either setting, is not given here.

\paragraph{Scaling of the quantum stage (current setting).} The number of shots needed to sample an
optimal sequence is $1/P_{\mathrm{opt}}$. For uniform random sampling an exponential fit gives a base
of $2.10$ over $N=12$--$28$ (2.00 over $N=19$--$28$). For the quantum stage we selected a parameter
rule from 55 candidates on $N=12$--$18$ only, then froze it. The fitted base is then $1.40$ over
$N=12$--$28$ (95\% interval 1.20--1.66, bootstrap over $N$) and $1.61$ on the held-out range
$N=19$--$28$. $P_{\mathrm{opt}}$ fluctuates strongly from one $N$ to the next, so these bases are
uncertain. They are well below random sampling and are not below the roughly $1.34^N$ of classical
MTS.

\paragraph{Effect on the classical search (earlier setting).} We measured the effect on MTS within a
controlled seeding study, using the earlier, fixed setting of the quantum stage, whose fitted base
over $N=12$--$28$ is 1.82. All arms share one MTS implementation following the QE-MTS
specification~\cite{cadavid2025} (population 100) and one counter that records every energy
evaluation, including the scoring of sampled strings. Each arm draws 1{,}000 strings from its source
and seeds the population either with the 100 best distinct strings (\emph{diverse}) or with 100
copies of the best one (\emph{clone}, as in QE-MTS). The sources are the \bq{} quantum stage, the
first-order DCQO circuit of QE-MTS~\cite{cadavid2025} and uniform random strings; an unseeded MTS
is the baseline. Each arm has 10 sample sets times 10 search seeds per $N$, and all 8{,}300 runs
reached the optimum. Table~\ref{tab:seed} reports the geometric mean over $N=16$--$24$ of the ratio of
median evaluations, with 95\% two-stage bootstrap intervals.

\begin{table}[!htb]
\centering
\caption{Seeding comparison in noiseless simulation, $N=16$--$24$. Ratio of median evaluations to
the optimum (geometric mean over $N$; $<1$ means the first arm is faster), with 95\% two-stage
bootstrap intervals. The \bq{} arm uses the earlier parameter setting.}
\label{tab:seed}
\small
\begin{tabular}{lcc}
\toprule
Comparison & Ratio & 95\% interval \\
\midrule
\bq{} diverse vs.\ unseeded MTS & 0.21 & [0.17, 0.25] \\
\bq{} diverse vs.\ random diverse & 0.18 & [0.14, 0.21] \\
\quad same, only $N=21$, $24$ (optimum rarely among the shots) & 0.86 & [0.39, 1.35] \\
DCQO diverse vs.\ random diverse & 0.81 & [0.65, 1.01] \\
DCQO diverse vs.\ unseeded MTS & 0.96 & [0.77, 1.23] \\
\midrule
Clone vs.\ diverse, \bq{} seeds & 1.83 & [1.08, 2.18] \\
Clone vs.\ diverse, DCQO seeds & 1.91 & [1.64, 2.86] \\
Clone vs.\ diverse, random seeds & 2.02 & [1.52, 2.61] \\
\bottomrule
\end{tabular}
\end{table}

Three results follow. First, \bq{} seeding lowers the median cost to $0.21\times$ that of unseeded
MTS, but the gain comes almost entirely from the quantum stage sampling an optimal sequence
directly. In 720 of the 900 \bq{}-seeded runs the optimum was already among the 1{,}000 shots, at
all of $N=16$--$19$, $22$ and $23$ and in 90 of 100 runs at $N=20$. At $N=21$ and $24$, where this
happened in 10 and 20 of 100 runs, the \bq{}-seeded search is not significantly faster than with
random diverse seeds ($0.86\times$ [0.39, 1.35]). This is a prefactor effect at small $N$ in noiseless
simulation, not a speedup. Second, a better seed \emph{distribution} alone does not help: DCQO samples
have a mean energy about $0.67\times$ that of uniform samples, yet DCQO-seeded and random-seeded
searches are statistically indistinguishable. Third, cloning the best seed costs about a factor of two
for every seed source; seed diversity matters more than seed source at these sizes.

The comparison above used the earlier setting. Repeating it with the current setting, and at larger
$N$ with hardware samples, is the next step (Section~\ref{sec:limits}). At $N=67$ the classical stage
alone is fast: a skew-symmetric memetic search started from random sequences reached the best known
energy $E=241$ in 30 of 30 runs, with a median of about 17\,s per run on one CPU core.

\section{Relation to QE-MTS}\label{sec:related}
QE-MTS~\cite{cadavid2025} and \bq{} share the idea of seeding MTS with quantum samples. They differ in
four respects. (i) \emph{Circuit:} QE-MTS samples a first-order DCQO circuit with two- and four-body
counterdiabatic terms; \bq{} uses a single-step quantum walk with a pruned cost Hamiltonian on
hardware, and a deeper walk in simulation. (ii) \emph{Encoding:} \bq{}'s hardware stage uses the
skew-symmetric encoding with $(N-1)/2$ qubits, which reaches $N=67$ on 33 qubits but covers only odd
$N$ and skew-symmetric sequences. (iii) \emph{Seeding:} QE-MTS clones the best sample; \bq{} seeds
with distinct samples, which Table~\ref{tab:seed} shows is about twice as fast for every source.
(iv) \emph{Evidence:} QE-MTS reports a scaling exponent from simulation over $N=27$--$37$; we report a
hardware test against a matched control together with a small-$N$ simulated comparison against
DCQO and random seeds. Our seeding study does not reach $N=27$--$37$, so it does not test the QE-MTS
scaling claim.

\section{Discussion and limitations}\label{sec:limits}
\paragraph{What the hardware result establishes.} On two processors, a 26--33-qubit circuit with about
190 two-qubit gates produces an output distribution that depends on the encoded LABS coefficients, in
the predicted direction and with the predicted magnitude. The matched control rules out circuit
shape, compilation and readout bias as explanations; the 98 consistent repeats and the agreement with
the forecast make a chance fluctuation implausible.

\paragraph{What it does not establish.}
\begin{itemize}
\item \emph{No competitive solution quality.} The effect is a shift of the mean, $0.7$--$1.0\%$ of the
random mean energy at $N=67$. The best sampled energies are far from the best known
(Table~\ref{tab:best}).
\item \emph{No speedup.} Classical memetic search reaches the best known energy at $N=67$ in seconds.
In simulation the quantum stage's sampling cost does not improve on classical MTS, and its benefit
to the search at $N\le 24$ is a prefactor effect from sampling the optimum directly
(Section~\ref{sec:sim}).
\item \emph{A heavily pruned Hamiltonian.} Design~B keeps 40 of 1{,}905--3{,}913 terms. The circuit
encodes the dominant two- and four-body couplings, not the full problem.
\item \emph{Odd $N$ and skew-symmetric sequences only.} Even $N$, and optima that are not
skew-symmetric, are outside the hardware encoding.
\end{itemize}

\paragraph{Caveats on the analysis.} The value $K=40$ was chosen after the design-A circuits at
$N=53$--$65$, with 383--562 two-qubit gates, had shown no consistent signal; design~B is therefore a
second experiment, specified before it was run, not a continuation of the first. Its
forecast is a model prediction only at $N=53$; the other four values are extrapolations. The loss
model pools two processors and one day of calibration data, and the fitted rate is an effective
quantity that absorbs single-qubit, idling and readout errors. The random baseline is computed
classically and is not measured on the device; the encoded-versus-control comparison does not depend
on it. We tested 13 lengths on each of two devices. The weakest single-device result is $z=2.5$
(\texttt{ibm\_fez}, $N=49$), and every length has $\zc\ge 5.3$.

\paragraph{Outlook.} The loss model gives a concrete target: halving the effective loss per gate
would roughly double the number of terms that can be carried at fixed signal. The same procedure,
measuring the loss on small instances and then sizing the circuit, applies to other problems with
dense higher-order cost functions. The next steps for \bq{} are (1) feeding hardware samples into the
classical stage, with a matched control, to measure the end-to-end effect; (2) repeating the seeding
comparison with the current parameter setting and at larger $N$; (3) deeper circuits that carry more
of the cost function as two-qubit error rates fall; and (4) a hardware encoding for even $N$.

\section*{Code and data availability}
The following are available from the authors on request: the per-shot hardware bitstrings of all four jobs with their circuit labels, the IBM Quantum
job identifiers (\texttt{db3t7bklf4us73c1t070}, \texttt{db3u94cvf2bc73ctput0} for design~A;
\texttt{db3v4vcvf2bc73ctr72g}, \texttt{db3vhqklf4us73c20310} for design~B), the analysis scripts
that regenerate every hardware table and figure from the bitstrings, the random-baseline code, and
the seeding-study runs and analysis. The hardware circuits, including their angles, are fully
specified in Section~\ref{sec:method}. Not released: the parameter rule of the deeper simulated
circuit of Section~\ref{sec:sim} and the code that implements it.

\section*{Acknowledgments}
We thank Shyam Dhamapurkar (MIT World Peace University, Pune) for his thoughtful comments on the
manuscript. We acknowledge the use of IBM Quantum Credits via the IBM Quantum Startups Program for
this work. The views expressed are those of the authors and do not reflect the official policy or
position of IBM or the IBM Quantum Platform team.

\bibliographystyle{unsrtnat}
\bibliography{bloqseed_labs}

@article{bernasconi1987,
  author  = {Bernasconi, J.},
  title   = {Low autocorrelation binary sequences: statistical mechanics and configuration space analysis},
  journal = {Journal de Physique},
  volume  = {48},
  number  = {4},
  pages   = {559--567},
  year    = {1987},
  doi     = {10.1051/jphys:01987004804055900}
}

@article{mertens1996,
  author        = {Mertens, S.},
  title         = {Exhaustive search for low-autocorrelation binary sequences},
  journal       = {Journal of Physics A: Mathematical and General},
  volume        = {29},
  number        = {18},
  pages         = {L473--L481},
  year          = {1996},
  doi           = {10.1088/0305-4470/29/18/005},
  eprint        = {cond-mat/9605050},
  archivePrefix = {arXiv}
}

@article{packebusch2016,
  author        = {Packebusch, Tom and Mertens, Stephan},
  title         = {Low autocorrelation binary sequences},
  journal       = {Journal of Physics A: Mathematical and Theoretical},
  volume        = {49},
  number        = {16},
  pages         = {165001},
  year          = {2016},
  doi           = {10.1088/1751-8113/49/16/165001},
  eprint        = {1512.02475},
  archivePrefix = {arXiv}
}

@article{gallardo2009,
  author  = {Gallardo, Jos{\'e} E. and Cotta, Carlos and Fern{\'a}ndez, Antonio J.},
  title   = {Finding low autocorrelation binary sequences with memetic algorithms},
  journal = {Applied Soft Computing},
  volume  = {9},
  number  = {4},
  pages   = {1252--1262},
  year    = {2009},
  doi     = {10.1016/j.asoc.2009.03.005}
}

@article{boskovic2017,
  author        = {Bo{\v{s}}kovi{\'c}, Borko and Brglez, Franc and Brest, Janez},
  title         = {Low-autocorrelation binary sequences: On improved merit factors and runtime predictions to achieve them},
  journal       = {Applied Soft Computing},
  volume        = {56},
  pages         = {262--285},
  year          = {2017},
  doi           = {10.1016/j.asoc.2017.02.024},
  eprint        = {1406.5301},
  archivePrefix = {arXiv}
}

@misc{gpu_mts2025,
  author        = {Zhang, Zhiwei and Shen, Jiayu and Kumar, Niraj and Pistoia, Marco},
  title         = {New Improvements in Solving Large {LABS} Instances Using Massively Parallelizable Memetic Tabu Search},
  year          = {2025},
  eprint        = {2504.00987},
  note          = {arXiv:2504.00987},
  archivePrefix = {arXiv}
}

@article{shaydulin2024,
  author        = {Shaydulin, Ruslan and Li, Changhao and Chakrabarti, Shouvanik and others},
  title         = {Evidence of scaling advantage for the quantum approximate optimization algorithm on a classically intractable problem},
  journal       = {Science Advances},
  volume        = {10},
  number        = {22},
  pages         = {eadm6761},
  year          = {2024},
  doi           = {10.1126/sciadv.adm6761},
  eprint        = {2308.02342},
  archivePrefix = {arXiv}
}

@misc{farhi2014,
  author        = {Farhi, Edward and Goldstone, Jeffrey and Gutmann, Sam},
  title         = {A Quantum Approximate Optimization Algorithm},
  year          = {2014},
  eprint        = {1411.4028},
  note          = {arXiv:1411.4028},
  archivePrefix = {arXiv}
}

@article{hegade2022,
  author        = {Hegade, Narendra N. and Chen, Xi and Solano, Enrique},
  title         = {Digitized counterdiabatic quantum optimization},
  journal       = {Physical Review Research},
  volume        = {4},
  number        = {4},
  pages         = {L042030},
  year          = {2022},
  doi           = {10.1103/PhysRevResearch.4.L042030},
  eprint        = {2201.00790},
  archivePrefix = {arXiv}
}

@article{cadavid2024bfdcqo,
  author        = {Gomez Cadavid, Alejandro and Dalal, Archismita and Simen, Anton and Solano, Enrique and Hegade, Narendra N.},
  title         = {Bias-field digitized counterdiabatic quantum optimization},
  journal       = {Physical Review Research},
  volume        = {7},
  number        = {2},
  pages         = {L022010},
  year          = {2025},
  doi           = {10.1103/PhysRevResearch.7.L022010},
  eprint        = {2405.13898},
  archivePrefix = {arXiv}
}

@misc{cadavid2025,
  author        = {Gomez Cadavid, Alejandro and Chandarana, Pranav and Romero, Sebasti{\'a}n V. and Trautmann, Jan and Solano, Enrique and Patti, Taylor Lee and Hegade, Narendra N.},
  title         = {Scaling advantage with quantum-enhanced memetic tabu search for {LABS}},
  year          = {2025},
  eprint        = {2511.04553},
  note          = {arXiv:2511.04553},
  archivePrefix = {arXiv}
}

@misc{pce2025,
  author        = {Sciorilli, Marco and Camilo, Giancarlo and Maciel, Thiago O. and Canabarro, Askery and Borges, Lucas and Aolita, Leandro},
  title         = {A competitive {NISQ} and qubit-efficient solver for the {LABS} problem},
  year          = {2025},
  eprint        = {2506.17391},
  note          = {arXiv:2506.17391},
  archivePrefix = {arXiv}
}

@article{koch2025qoblib,
  author        = {Koch, Thorsten and Bernal Neira, David E. and Chen, Ying and others},
  title         = {The Quantum Optimization Benchmarking Library},
  journal       = {Nature Computational Science},
  volume        = {6},
  number        = {6},
  pages         = {653--671},
  year          = {2026},
  doi           = {10.1038/s43588-026-00991-1},
  eprint        = {2504.03832},
  archivePrefix = {arXiv}
}

@misc{qiskit2024,
  author        = {Javadi-Abhari, Ali and Treinish, Matthew and Krsulich, Kevin and Wood, Christopher J. and Lishman, Jake and Gacon, Julien and Martiel, Simon and Nation, Paul D. and Bishop, Lev S. and Cross, Andrew W. and Johnson, Blake R. and Gambetta, Jay M.},
  title         = {Quantum computing with {Q}iskit},
  year          = {2024},
  eprint        = {2405.08810},
  note          = {arXiv:2405.08810},
  archivePrefix = {arXiv}
}

@misc{rustiq,
  author        = {Goubault de Brugi{\`e}re, Timoth{\'e}e and Martiel, Simon},
  title         = {Faster and shorter synthesis of {H}amiltonian simulation circuits},
  year          = {2024},
  eprint        = {2404.03280},
  note          = {arXiv:2404.03280},
  archivePrefix = {arXiv}
}

@article{wallman2016,
  author  = {Wallman, Joel J. and Emerson, Joseph},
  title   = {Noise tailoring for scalable quantum computation via randomized compiling},
  journal = {Physical Review A},
  volume  = {94},
  number  = {5},
  pages   = {052325},
  year    = {2016},
  doi     = {10.1103/PhysRevA.94.052325}
}

@article{viola1999,
  author  = {Viola, Lorenza and Knill, Emanuel and Lloyd, Seth},
  title   = {Dynamical Decoupling of Open Quantum Systems},
  journal = {Physical Review Letters},
  volume  = {82},
  number  = {12},
  pages   = {2417--2421},
  year    = {1999},
  doi     = {10.1103/PhysRevLett.82.2417}
}

\clearpage
\appendix
\section{Design A at all sizes}\label{app:designA}
Table~\ref{tab:a} gives the per-device design-A results. The rows below the rule are the circuits at
$N=53$--$65$ that ran in the same two jobs with the design-A term counts.

\begin{table}[!htb]
\centering
\caption{Design A. Gains in units of $\srand$ (standard error $\approx 0.007$); $z$ is the
encoded-versus-control Welch statistic. Two-qubit gate counts are for \texttt{ibm\_kingston};
\texttt{ibm\_fez} differs by at most two gates. Below the rule: $N=53$--$65$ with the design-A
term counts ($K=76$--$98$, 383--562 two-qubit gates). There is no consistent signal at those
sizes.}
\label{tab:a}
\small
\begin{tabular}{rrrr|rrr|rrr|r}
\toprule
 & & & & \multicolumn{3}{c|}{\texttt{ibm\_kingston}} & \multicolumn{3}{c|}{\texttt{ibm\_fez}} & \\
$N$ & Qubits & $K$ & Gates & enc. & ctrl. & $z$ & enc. & ctrl. & $z$ & $\zc$ \\
\midrule
21 & 10 & 15 & 65 & $+0.253$ & $+0.084$ & $20.0$ & $+0.275$ & $+0.073$ & $23.1$ & $30.5$ \\
25 & 12 & 22 & 98 & $+0.176$ & $-0.014$ & $19.3$ & $+0.151$ & $-0.002$ & $15.4$ & $24.6$ \\
29 & 14 & 30 & 148 & $+0.153$ & $+0.016$ & $14.4$ & $+0.130$ & $+0.007$ & $12.4$ & $18.9$ \\
33 & 16 & 38 & 172 & $+0.133$ & $+0.001$ & $13.5$ & $+0.109$ & $-0.012$ & $11.9$ & $17.9$ \\
37 & 18 & 45 & 222 & $+0.075$ & $+0.011$ & $6.4$ & $+0.084$ & $-0.009$ & $9.1$ & $10.9$ \\
41 & 20 & 53 & 267 & $+0.057$ & $+0.016$ & $4.0$ & $+0.049$ & $-0.011$ & $5.6$ & $6.8$ \\
45 & 22 & 60 & 292 & $+0.056$ & $-0.004$ & $5.8$ & $+0.055$ & $+0.012$ & $4.3$ & $7.1$ \\
49 & 24 & 68 & 351 & $+0.050$ & $-0.013$ & $6.2$ & $+0.041$ & $+0.015$ & $2.5$ & $6.2$ \\
\midrule
53 & 26 & 76 & 383 & $+0.020$ & $-0.002$ & $2.1$ & $+0.032$ & $+0.019$ & $1.3$ & $2.4$ \\
57 & 28 & 83 & 443 & $+0.010$ & $-0.014$ & $2.2$ & $+0.029$ & $+0.001$ & $2.7$ & $3.5$ \\
61 & 30 & 91 & 502 & $+0.012$ & $+0.009$ & $0.3$ & $+0.029$ & $+0.012$ & $1.7$ & $1.4$ \\
65 & 32 & 98 & 562 & $-0.004$ & $+0.000$ & $-0.4$ & $-0.003$ & $+0.002$ & $-0.5$ & $-0.6$ \\
\bottomrule
\end{tabular}
\end{table}

\end{document}